\documentclass[a4paper, 10pt, twocolumn]{article} 
\usepackage[british]{babel}
\usepackage{microtype}
\usepackage{amsmath,amsfonts,amsthm}
\usepackage[svgnames,table]{xcolor}
\definecolor{GammaDarkGreen}{rgb}{0.113,0.278,0.2745}
\definecolor{GammaCharcoal}{rgb}{0.0706, 0.0706, 0.0706}
\definecolor{GammaRed}{HTML}{B71325}
\definecolor{GammaGreen}{HTML}{004846}
\usepackage{booktabs}
\usepackage{lastpage}
\usepackage{graphicx}
\usepackage{enumitem}
\setlist{leftmargin=*,itemsep=0.4ex,parsep=0ex,topsep=0.8ex,partopsep=0ex}
\setlist[itemize]{label=\color{GammaRed}$\triangleright$}
\usepackage{sectsty}
\chapterfont{\normalfont\Large\color{GammaRed}}
\sectionfont{\normalfont\Large\color{GammaRed}}
\subsectionfont{\normalfont\large\color{GammaCharcoal}}
\subsubsectionfont{\normalfont\normalsize\color{GammaGreen}}

\usepackage{subfig}

\usepackage{caption}
\DeclareCaptionLabelFormat{abbrevfig}{\color{GammaRed}Fig.\ #2}
\DeclareCaptionLabelFormat{abbrevtab}{\color{GammaRed}Tab.\ #2}
\usepackage[pdftex]{hyperref}
\pdftrailerid{}
\hypersetup{colorlinks=true,linkcolor=GammaDarkGreen,citecolor=GammaDarkGreen,filecolor=GammaDarkGreen,urlcolor=GammaDarkGreen}

\addto\extrasenglish{%
}

\usepackage{geometry}
\usepackage[utf8]{inputenc}
\usepackage[T1]{fontenc}
\IfFileExists{nimbusmononarrow.sty}{\usepackage{nimbusmononarrow}}{}
\usepackage{tgheros}
\usepackage{sansmath}
\usepackage{fancyhdr}
\usepackage{titling}

\newcommand{\authorstyle}[1]{{\large\color{GammaCharcoal}#1}}
\newcommand{\institution}[1]{{\footnotesize\itshape\color{GammaDarkGreen}#1\/}}

\pretitle{%
    \noindent
    \begin{minipage}[t]{0.63\textwidth}\vspace{20pt}
        \LARGE\color{GammaRed}
}

\posttitle{%
    \end{minipage}%
    \hfill
    \begin{minipage}[t]{0.33\textwidth}\vspace{-50pt}
        \raggedleft
        \includegraphics[width=\linewidth]{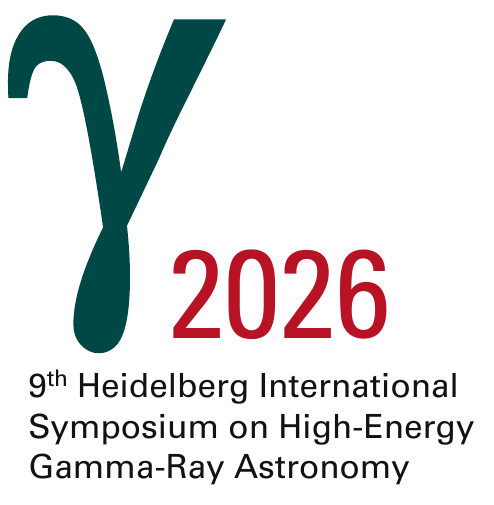}
    \end{minipage}%
}

\preauthor{\color{GammaDarkGreen}}
\postauthor{}
\predate{\begin{flushleft}\large\color{GammaRed}}
\postdate{\par\end{flushleft}}

\usepackage{lettrine}
\usepackage{xstring}
\newcommand{\initial}[1]{\lettrine[lines=2,findent=4pt,nindent=0pt]{\color{GammaRed}\emph{#1}}{}}
\newcommand{\lettrineabstract}[1]{\StrLeft{#1}{1}[\firstletter]\initial{\firstletter}\emph{{\StrGobbleLeft{#1}{1}}}}

\usepackage[backend=bibtex,style=numeric-comp,sorting=none,giveninits=true,citestyle=numeric]{biblatex}
\usepackage[autostyle=true]{csquotes}

\usepackage{lipsum}  
\def\lapp{\ifmmode\stackrel{<}{_{\sim}}\else$\stackrel{<}{_{\sim}}$\fi}
\def\gapp{\ifmmode\stackrel{>}{_{\sim}}\else$\stackrel{>}{_{\sim}}$\fi}
\usepackage{graphicx}
\DeclareUnicodeCharacter{2500}{\textemdash}
\usepackage{multirow}
\usepackage{color}
\usepackage{amsmath}
\usepackage{soul}
\usepackage{hyperref}
\usepackage{mathrsfs}

\title{
    Comparing Evolutionary One-Zone and Stationary Multi-Zone Models of Broadband Emission from Pulsar Wind Nebulae
}

\author{
	\authorstyle{Hongjun~An\textcolor{GammaDarkGreen}{\textsuperscript{1}}}
	\authorstyle{Giulia~Brunelli\textcolor{GammaDarkGreen}{\textsuperscript{2,3}}}
	\authorstyle{Chanho~Kim\textcolor{GammaDarkGreen}{\textsuperscript{1}}}
	\newline\newline
    {\footnotesize
        \textsuperscript{\color{GammaDarkGreen}1}\institution{Department of Astronomy and Space Science, Chungbuk National University, Cheongju, 28644, Republic of Korea}\\
        \textsuperscript{\color{GammaDarkGreen}2}\institution{Dipartimento di Fisica e Astronomia (DIFA) ``Augusto Righi'', Universit{\`a} di Bologna, via Gobetti 93/2, 40129 Bologna, Italy}\\
        \textsuperscript{\color{GammaDarkGreen}3}\institution{INAF - Osservatorio di Astrofisica e Scienza dello spazio di Bologna, Via Piero Gobetti 93/3, 40129 Bologna, Italy}
    }\\
}

\date{\today}
\newcommand{\website}{\href{https://plan.events.mpg.de/event/543/}{Proceedings of the 9th Heidelberg Gamma-Ray Symposium}} 

\begin{document}
\sansmath\maketitle
\thispagestyle{fancy}

\lettrineabstract{We compare evolutionary one-zone (EOZ) and multi-zone (MZ) models of radio-to-gamma-ray emission from pulsar wind nebulae (PWNe). We review published results for the young PWN G0.9+0.1 and the more evolved PWN CTB~87, and extend the comparison to the young PWN G54.1+0.3. Both frameworks reproduce the broadband spectral energy distributions (SEDs) of the two young nebulae, yielding similar parameter estimates and overall SED shapes. For CTB~87, both the predicted SED shapes and the inferred parameters differ between the frameworks. The EOZ model captures the overall spectral shape through a particle population cooled during reverse-shock compression but does not account for spatial variations in the X-ray spectrum. Conversely, the MZ model better describes the radial X-ray profiles but does not reproduce the full broadband SED. This case motivates a time-dependent multi-zone model that combines spatial transport with temporal evolution.
}

\section{Introduction}
\label{sec1}
Pulsar wind nebulae (PWNe) form when the relativistic, magnetized winds of rotation-powered pulsars interact with their surroundings. Electrons and positrons (hereafter collectively termed electrons) are accelerated at or near the wind termination shock and radiate as they propagate through the nebula. Synchrotron emission generally dominates from radio to X-ray energies, while inverse Compton (IC) scattering of ambient photons produces gamma rays. These processes generate the characteristic double-hump spectral energy distribution (SED). The synchrotron spectrum depends on the electron distribution and magnetic field, whereas the IC spectrum depends on the electron and target photon distributions. As the PWN evolves and interacts with its surroundings, its properties such as magnetic field and the electron distribution alter. Additionally, the electrons undergo adiabatic and radiative losses as they propagate outward. These temporal and spatial evolutions imprint signatures in the broadband SED and in the trend that the spectrum varies across the nebula. 

Consequently, modeling the broadband emission is crucial for constraining the PWN properties. Evolutionary one-zone (EOZ) frameworks (e.g., \cite{Gelfand2009}) follow the temporal history of a nebula and predict its spatially integrated SED. However, they do not predict radial changes in the multiband spectrum or the energy dependence of the nebular size. These observables provide complementary constraints on particle transport and radiative losses that multi-zone (MZ) frameworks can address \cite{Park2023b,Liu2020}. Although both frameworks have been applied to various PWNe, direct comparisons of their results are limited to a few sources \cite{Brunelli2026,Park2026}.

Here, we review published comparisons for G0.9+0.1 \cite{Brunelli2026} and CTB~87 \cite{Park2026}, and extend the analysis to G54.1+0.3. Section~\ref{sec2} describes the models, Section~\ref{sec3} presents the source comparisons, and Sections~\ref{sec4} and \ref{sec5} discuss and summarize the results.

\section{PWN Emission Models}
\label{sec2}

\subsection{Evolutionary One-zone Model}
\label{sec2_1}
In EOZ frameworks (e.g., \cite{Gelfand2009}), a PWN expanding inside a supernova remnant (SNR) is modeled as a spherical bubble with uniform internal pressure and magnetic field  ($B$) strength. As the pulsar injects relativistic particles and magnetic energy, the bubble expands and sweeps the surrounding ejecta into a thin shell, with its dynamics governed by the pressure balance between the PWN and the shell \cite{Reynolds1984}.

The model tracks the time evolution of the termination shock (TS) radius, the PWN outer boundary, and the SNR shell, as well as $B$ and the volume-integrated electron distribution. The latter evolves as electrons undergo adiabatic and radiative losses. This dynamical evolution typically proceeds through an initial expansion into freely expanding ejecta, compression by the SNR reverse shock, and subsequent re-expansion. Reverse-shock compression can substantially strengthen $B$ and enhance synchrotron cooling, producing a distinct cooled electron population that can give rise to additional structure in the SED.

Although the EOZ framework reproduces the broadband SEDs of PWNe (e.g., \cite{Torres2014}), it is restricted to spatially integrated emission. Therefore, it cannot predict radial variations in surface brightness or spectral shape (e.g., photon index) arising from spatial variations in $B$, flow velocity, and particle transport. Multi-zone models can address this limitation.

\subsection{Stationary Multi-zone Model}
\label{sec2_2}
MZ models account for spatial variations in PWN properties using phenomenological prescriptions. While several models exist \cite{Liu2020,VanEtten2011}, we adopt the framework of \cite{Park2023b}, which has been applied to multiple systems \cite{Park2023a,Kim2024,Park2025}. In this model, electrons with a certain spectrum are injected at the TS and are transported by prescribed advection and energy-dependent diffusion. Spatial evolution of the nebula properties, the radial flow velocity and $B$ with a distance from the pulsar, are parameterized as power laws, assuming magnetic-flux conservation. The electron distribution varies with radius as electrons undergo synchrotron, IC, and adiabatic energy losses during transport.

Outside the PWN boundary, $B$ is set to a constant interstellar value and the bulk flow speed is set to zero. Nevertheless, electrons continue to diffuse and emit synchrotron and IC radiation in a larger region than the X-ray PWN size. The computed emission is projected along the line of sight and integrated over the relevant apertures for comparison with the broadband SED and the radial profiles of X-ray surface brightness and photon index ($\Gamma$).

This model accounts for changes in the particle injection rate due to the pulsar's spin-down history, as in \cite{Gelfand2009}. However, the prescribed flow and $B$ profiles are stationary. Consequently, the model does not capture their changes due to a reverse-shock interaction.

\section{Comparison of the EOZ and MZ Frameworks}
\label{sec3}
Both frameworks predict spatially integrated radio-to-gamma-ray SEDs that constrain key PWN properties such as the mean $B$ and electron distributions (e.g., slope and maximum energy). The dynamical and evolutionary history can strongly affect present-day PWN properties. In EOZ models, rapid cooling during reverse-shock compression can produce a relic electron population that enhances radio and GeV emission. The EOZ model also keeps electrons within the nebula rather than allowing diffusive escape, potentially lowering the required injection rate, $B$, or seed photon density to match the data. 

The MZ model provides additional constraints through radial profiles and energy-dependent source sizes. Radial variations in the X-ray $\Gamma$ and surface brightness probe the interplay between particle transport and radiative cooling, constraining the radial profiles of $B$, diffusion, and flow speed. It is important to note that diffusion can carry electrons outside the emission zone, reducing the predicted flux within it. To match the observational data, this reduction needs to be compensated for by a stronger $B$ for synchrotron emission or a higher target photon density for IC emission.

In summary, the EOZ model follows the nebula's dynamical history and predicts spatially integrated emission, whereas the MZ model follows spatial transport and also predicts spatially resolved emission. These differences can lead the two frameworks to infer different parameters even when they are applied to the same data. However, these models may infer similar values for shared parameters when the processes they treat differently have little effect on the observables. Below, we first review the published comparisons for G0.9+0.1 and CTB~87, then use G54.1+0.3 to test whether the agreement found for G0.9+0.1 extends to another young PWN.

\subsection{Young PWN: G0.9+0.1}
\label{sec3_1}

\begin{figure}
    \centering
    \includegraphics[width=8.5cm]{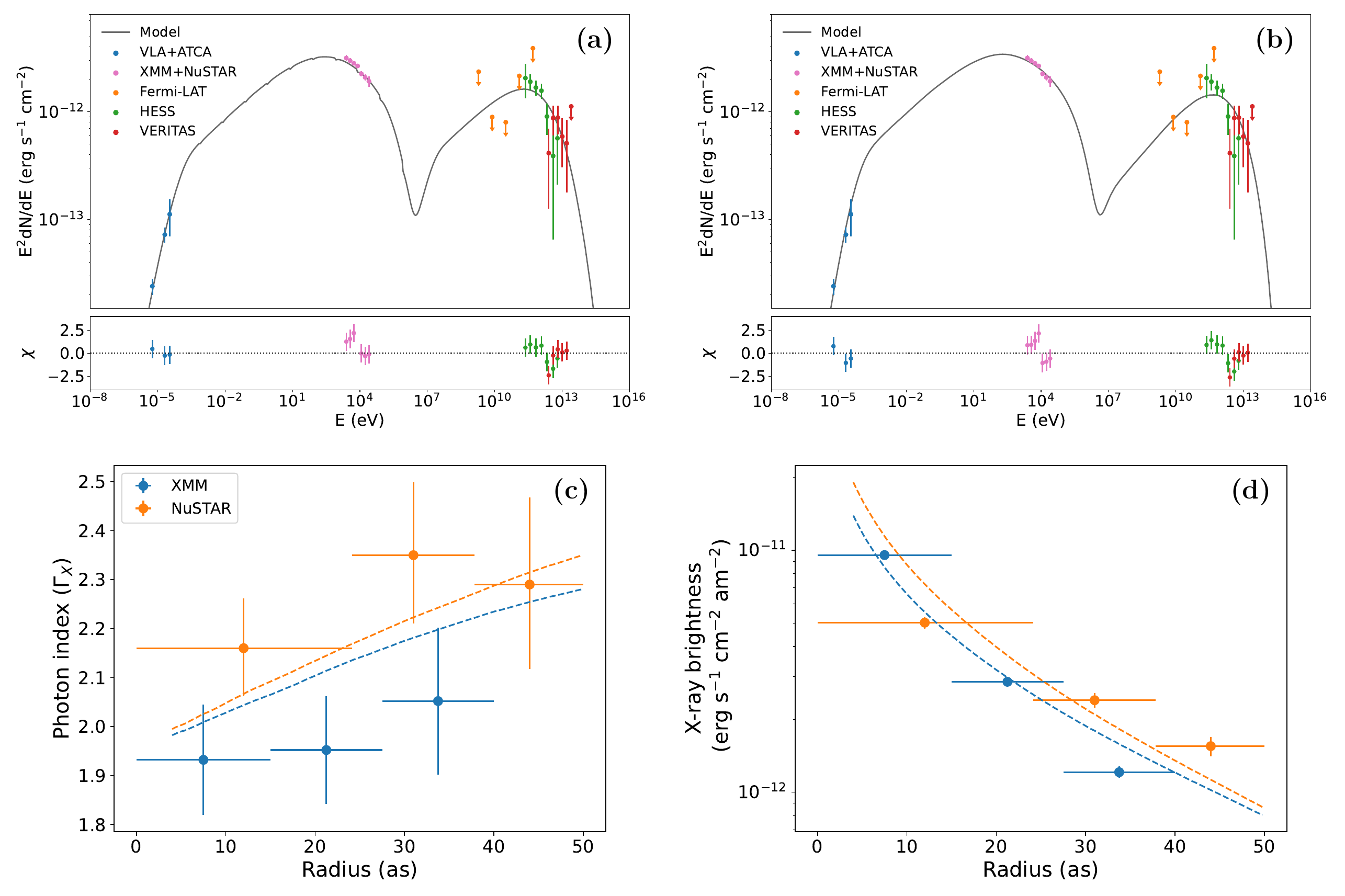}
    \caption{Broadband SED (data points) of the PWN G0.9+0.1 and model results from \cite{Brunelli2026}. Panels (a) and (b) show the EOZ and MZ SED models, respectively. Panels (c) and (d) show the MZ predictions for the radial profiles of X-ray photon index and surface brightness, respectively. The lower subpanels in (a) and (b) display residuals.}
    \label{fig1}
\end{figure}

G0.9$+$0.1 is a composite SNR near the Galactic center. Its PWN is powered by the young pulsar PSR~J1747$-$2809, which has a characteristic age of $\tau_c\sim5$\,kyr. Analyzing XMM-Newton and NuSTAR observations of the PWN, \cite{Brunelli2026} found that the 2--30\,keV spectrum is well described by a single power law (PL) with $\Gamma=2.12\pm0.07$. Their imaging analysis revealed an energy-dependent morphology, providing evidence for synchrotron burn-off as the highest-energy electrons cool while propagating away from the TS. The NuSTAR spectrum is marginally softer than the XMM-Newton spectrum, suggesting a possible cutoff or cooling break.

This cooling signature appears consistent with earlier reports of radial variations in $\Gamma$ across this PWN \cite{Porquet2003,Holler2012}; those studies found $\Gamma<1.6$
in the inner regions ($R<20''$). However, \cite{Brunelli2026} noted that dust scattering can strongly affect the inferred radial profiles in this heavily absorbed source ($N_{\rm H}>10^{23}\ \rm \ cm^{-2}$). Applying the dust-scattering correction of \cite{Jin2017} changed the XMM-Newton-inferred $\Gamma$ in the innermost region from $1.44\pm0.11$ to $1.93\pm0.11$. Thus, at least part of the apparent radial softening measured by \cite{Porquet2003,Holler2012} could arise from dust scattering rather than intrinsic synchrotron cooling. Uncertainties in the scattering model and in the cross-calibration between instruments also reduce the significance of the tentative spectral break.

Because the intrinsic radial variation in $\Gamma$ could not be firmly established, \cite{Brunelli2026} compared the EOZ and MZ frameworks primarily using the spatially integrated broadband SED (Figure~\ref{fig1}a, b), although the MZ model also predicted radial X-ray profiles (Figure~\ref{fig1}c, d). Both models reproduce the observed SED well with a single-PL electron injection spectrum of index $p\approx 2.6$ and a cutoff near 2\,PeV. Other inferred parameters are also broadly consistent between the two frameworks and with previous SED studies of the PWN \cite{Torres2014,Tanaka2011,Zhu2018,Fiori2020}.

\begin{figure}
    \centering
    \includegraphics[width=7.8cm]{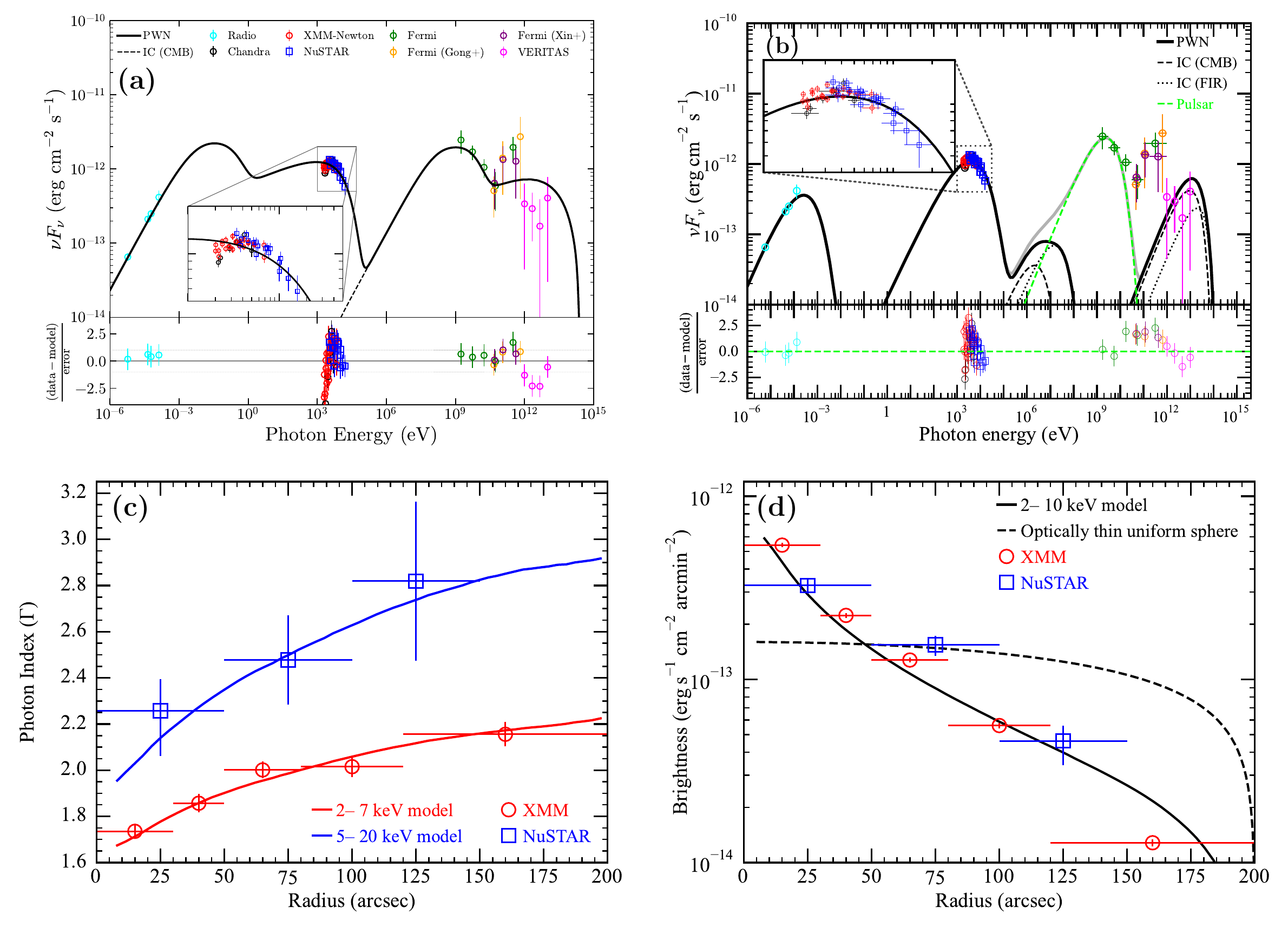}
    \caption{Broadband SED (data points) of the PWN CTB~87 and model results from \cite{Park2026}. Panels~(a) and (b) show the EOZ and MZ SED models, respectively, with residuals in the lower subpanels. Solid curves in panels~(c) and (d) show the MZ predictions for the radial profiles of X-ray surface brightness and photon index, respectively, while the dashed curve in panel~(d) shows the EOZ prediction.\label{fig2}}
\end{figure}

\subsection{Middle-aged PWN: CTB~87}
\label{sec3_2}
CTB~87 provides a distinct test case. It is powered by the middle-aged pulsar PSR~J2016$+$3711 with $\tau_c\approx 11$\,kyr, which is sufficiently long to generate prominent evolutionary effects. Notably, the radio and X-ray nebulae of CTB~87 are not co-spatial; the radio structure is offset by $\approx 100''$ from the pulsar, and the extended X-ray emission is spatially asymmetric. This morphology has been interpreted as evidence for a relic electron population formed by a reverse-shock interaction \cite{Matheson2013}. Using NuSTAR, Chandra, and XMM-Newton data, \cite{Park2026} found both significant X-ray spectral curvature and radial spectral softening.

Using their X-ray measurements and archival data, \cite{Park2026} constructed the broadband SED of CTB 87 and modeled it with both frameworks (Figure~\ref{fig2}a, b). The SED exhibits strong radio emission, a relatively narrow X-ray component, and a distinct bump in the GeV--TeV band. A model based solely on the single particle population inferred from the present-day X-ray nebula does not readily explain all these features. In the EOZ model, reverse-shock compression creates a cooled electron population that accounts for the radio and Fermi-LAT SEDs (Figure~\ref{fig2}a). In this solution, compression begins at a nebular age of $\sim$1.6\,kyr, reaches its maximum at $\sim4.7$\,kyr, and is followed by re-expansion \cite{Park2026}. While this solution captures the overall broadband SED, it does not fully reproduce the observed X-ray spectrum. Moreover, its one-zone treatment does not predict radial profiles.

By incorporating spatial variations in PWN properties, the MZ model better matches the X-ray SED and radial profiles (Figure~\ref{fig2}c and d). However, the electron population that fits the narrow X-ray component does not reproduce the high radio flux and the broad gamma-ray SED. This points to an additional contribution, such as emission from a separate electron population produced or modified by reverse-shock compression or a distinct acceleration process \cite{Park2026}.

The parameter sets inferred for this nebula by the two frameworks differ substantially. The EOZ model gives a maximum electron energy of $E_{e,\rm max}=325$\,TeV and $B=3.9\,\mu\mathrm{G}$, whereas the MZ model yields $E_{e,\rm max}=180$\,TeV and a mean $B=13\,\mu\mathrm{G}$ \cite{Park2026}. Moreover, these models predict qualitatively distinct SED shapes (Figure~\ref{fig2}a, b). Different geometries adopted for this morphologically complex source (e.g., asymmetric X-ray morphology) may account for part of the discrepancy. Reverse-shock compression in the EOZ model and diffusive escape in the MZ model also contributes to the different parameter values and SED shapes.

\begin{figure}
    \centering
    \includegraphics[width=8cm]{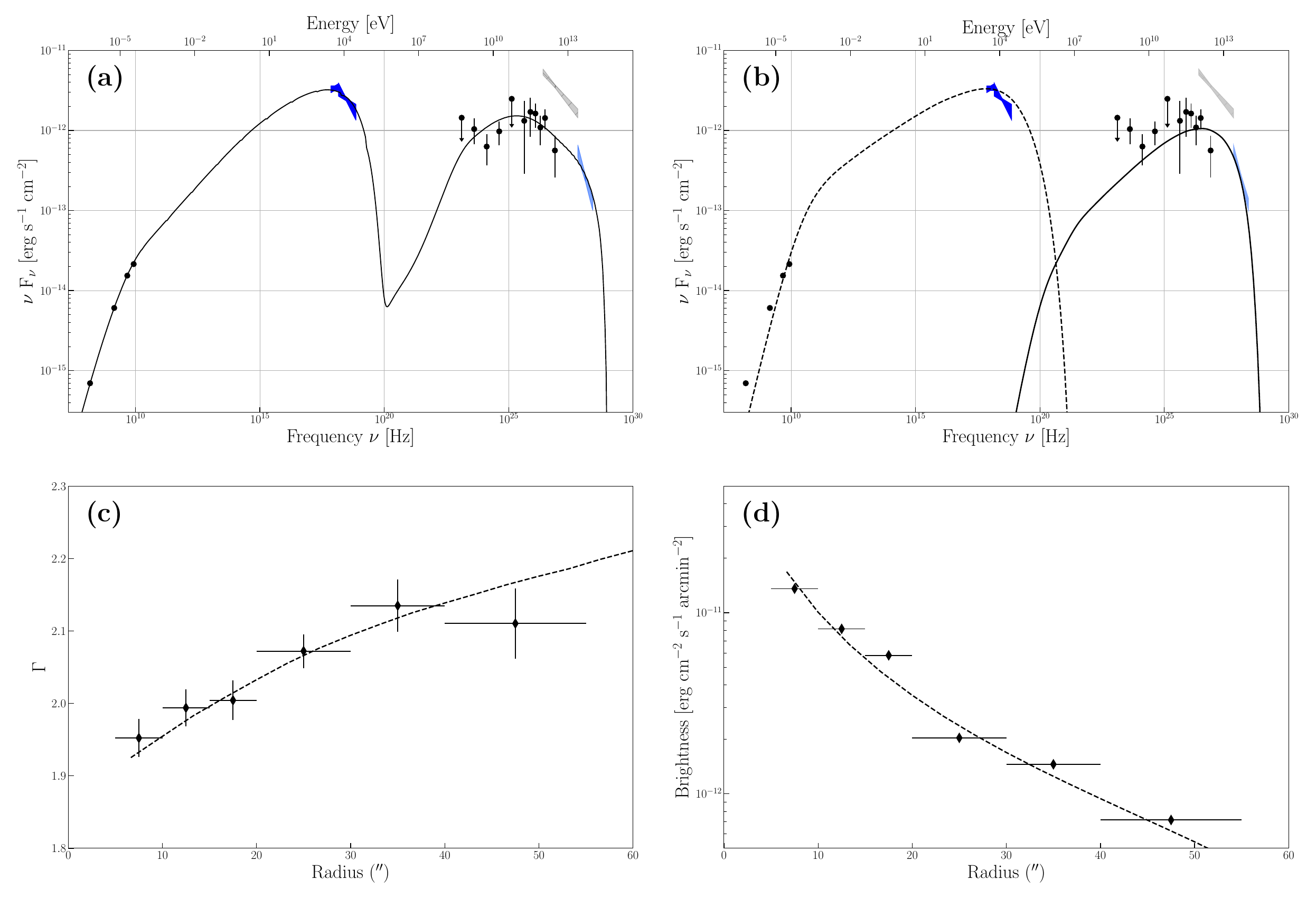}
    \caption{Broadband SED (data points) of the PWN G54.1$+$0.3. Curves show the EOZ and MZ SED models in panels (a) and (b), respectively. Panels (c) and (d) display the radial profiles of $\Gamma$ (c) and surface brightness (d) along with our MZ model results (curves). Panel (a) and data points in panel (b) are taken from \cite{Alford2025}, whereas panels (c)--(d) present results from this work.}
    \label{fig3}
\end{figure}

\subsection{Young PWN: G54.1$+$0.3}
\label{sec3_3}
G54.1$+$0.3 is a bright X-ray PWN powered by PSR~J1930$+$1852 with $\tau_c=2.9$\,kyr. Following a detection by LHAASO, the source was proposed as a leptonic PeVatron \cite{Alford2025}. The gamma-ray measurements span a broad energy range ($\sim$\,GeV to $\sim100$\,TeV) and constrain the IC component.

To complement the gamma-ray measurements, \cite{Alford2025} analyzed XMM-Newton and NuSTAR observations of the nebula. They reported an X-ray spectral break at $\approx 6$\,keV with $\Gamma$ steepening from $1.9$ to $2.4$, consistent with synchrotron cooling. They then applied an EOZ model to the broadband SED (Figure~\ref{fig3}a), obtaining a broken-PL electron injection spectrum with indices $p_1=2.29$ and $p_2=2.42$ and a maximum electron energy of $E_{e,\rm max}=400$\,TeV for a PWN $B$ of $7\,\mu\mathrm{G}$.

For the MZ analysis, we derived radial profiles of X-ray $\Gamma$ and surface brightness from archival XMM-Newton data (Figure~\ref{fig3}c, d). For a consistent comparison with the EOZ results, we adopted the same PWN age and pulsar braking index. Our MZ model reproduces both the broadband SED and the radial profiles (Figure~\ref{fig3}b--d) with a single-PL electron injection spectrum with index $p_1=2.45$. This modeling yielded $E_{e,\rm max}=405$\,TeV and a mean PWN $B$ of $15\,\mu\mathrm{G}$.

The two models agree on $E_{e,\rm max}$, but the MZ mean $B$ is approximately twice the EOZ value. Diffusive escape may contribute to the higher $B$ inferred by the MZ model; when fewer electrons remain within the extraction region, a stronger field may be needed to reproduce the observed X-ray flux. Parameter covariance may also contribute. Despite these differences, the two models give a more consistent description of G54.1+0.3 than of CTB 87; in particular, they predict very similar SED shapes for G54.1+0.3 (Figure~\ref{fig3}a, b).

\section{Discussion}
\label{sec4}
We compared SED model results for a selected sample of young and middle-aged PWNe.    For the two young PWNe, G0.9+0.1 and G54.1+0.3, both frameworks reproduced the spatially integrated broadband SED and inferred similar values of $E_{e,\rm max}$ for each source. The agreement does not extend to every parameter; for G54.1+0.3, the mean $B$ in the MZ analysis is approximately twice the EOZ field, which may reflect differences in particle transport such as diffusive escape in the MZ model or parameter covariance. Nevertheless, the predicted SED shapes remain similar despite this difference. This agreement for these two sources suggests that both frameworks can reproduce similar broadband SED shapes in young systems. This consistency may arise in part because electrons have had less time to escape via diffusion. Likewise, the electron population has not yet been modified by reverse-shock compression in systems that are still young and in their initial expansion phase

In contrast, for the middle-aged PWN CTB~87, the two frameworks yielded substantially different SED shapes and parameter estimates. The EOZ model reproduces the overall broadband SED, suggesting a particle population formed by reverse-shock compression, but, it neglects spatial variations in the emission. Conversely, the X-ray data CTB~87 show clear spatial variations in emission properties (e.g., Figure~\ref{fig3}c, d), indicating substantial spatial evolution of the PWN flow that requires the MZ framework to characterize. While the MZ model better match these spatial variations, it does not reproduce the broadband SED of CTB~87. These discrepancies stem primarily from different treatments of evolutionary effects; the EOZ model accounts for reverse-shock compression, whereas diffusive escape is included only in the MZ model. Both effects can leave distinct signatures in the broadband SED and alter the inferred parameters for this older system.

Because PWNe often exhibit spatial variations in their X-ray spectra (e.g., G54.1$+$0.3 and CTB~87) and complex SED shapes that neither EOZ or an MZ model alone cannot readily explain, advancing our understanding of PWN physics will require a time-dependent MZ model that combines dynamical evolution with particle transport. Observations of PWNe exhibiting strong signatures of dynamical evolution and spatial transport (such as CTB~87) will be essential to guide this effort. Systems with complex broadband SED shapes or spatial offsets among radio, X-ray, and TeV emission regions offer a valuable sample for probing temporal evolution, while spatially resolved multi-band spectral measurements (such as spectral-index maps in X-rays and gamma rays) enable detailed studies of electron transport across PWNe.

\section{Conclusion}
\label{sec5}
We compared EOZ and MZ models for three PWNe. Both frameworks reproduce the broadband SEDs of G0.9+0.1 and G54.1+0.3 and yield similar model parameters for each source, although their $B$ estimates are slightly different. The similar SED shapes predicted for these young PWNe suggest that the differences in their treatments of dynamical evolution and particle transport have a limited effect on the integrated spectra of these two young sources.

For the middle-aged PWN CTB~87, the SED shapes predicted by the two models and the inferred parameter values differ. The EOZ model better captures the overall broadband SED, whereas the MZ model better describes the radial X-ray profiles. Neither model alone satisfactorily explains both sets of observations, motivating a time-dependent multi-zone model. Developing and testing a time-dependent multi-zone model across a larger sample spanning different evolutionary stages would help determine when dynamical history should be included to obtain reliable PWN parameters.

\section*{Acknowledgments}
This work was supported by the National Research Foundation of Korea (NRF) grant funded by the Korea government (MSIT) (RS-2023-NR076359). CK acknowledges support from Basic Science Research Program through the National Research Foundation of Korea (NRF) funded by the Ministry of Education (RS-2025-25406195).

\printbibliography[title={References}]


%
%

\end{document}